\documentclass[final,3p,fleqn,authoryear]{elsarticle}
\usepackage[T1]{fontenc}
\usepackage{lmodern}
\usepackage{amsmath,amssymb,mathtools,bm}
\usepackage{graphicx,booktabs,array,microtype}
\usepackage[section]{placeins}
\usepackage{xcolor,tikz}
\usetikzlibrary{arrows.meta,calc,decorations.pathmorphing}
\usepackage[colorlinks=true,linkcolor=blue!45!black,citecolor=blue!45!black,urlcolor=blue!45!black]{hyperref}

\usepackage[authoryear]{natbib}

\newcommand{\B}{\mathbf B_e}
\newcommand{\LL}{\mathbf L}
\newcommand{\QQ}{\mathbf Q}
\newcommand{\Id}{\mathbf I}
\newcommand{\FF}{\mathbf F}
\newcommand{\GG}{\mathbf G}
\newcommand{\gradv}{(\nabla_x\vv)}
\newcommand{\DD}{\mathbf D}
\newcommand{\TT}{\mathbf T}
\newcommand{\Te}{\mathbf T_e}
\newcommand{\Ta}{\mathbf T_a}
\newcommand{\Tact}{\mathbf T_{\mathrm{act}}}
\newcommand{\Actensor}{\mathbf A}

\newcommand{\rr}{\mathbf r}
\newcommand{\xx}{\mathbf x}
\newcommand{\vv}{\mathbf v}
\newcommand{\ww}{\mathbf w_s}
\newcommand{\us}{\mathbf u_s}
\newcommand{\jj}{\mathbf j_s}
\newcommand{\Jt}{\mathbf J_t}
\newcommand{\Js}{\mathbf J_s}
\newcommand{\MM}{\mathbb M}
\newcommand{\II}{\mathbb I}
\newcommand{\dd}{\mathrm d}
\newcommand{\tr}{\operatorname{tr}}
\newcommand{\cv}{^{\triangledown}}
\newcommand{\ip}[2]{\left\langle #1,#2\right\rangle_{\GG}}
\newcommand{\normB}[1]{\left|#1\right|_{\GG}}
\newcommand{\teff}{\tau_{\mathrm{eff}}}
\newcommand{\fm}{\rho\frac{\partial\psi}{\partial\B^{-1}}}
\newcommand{\Dr}{\mathbf D_r}
\newcommand{\dmu}{\Delta\mu}
\graphicspath{{./},{./fig/}}

\journal{Journal of the Mechanics and Physics of Solids}
\date{\today}
\begin{document}
\begin{frontmatter}
\title{A transient-network theory of active soft matter \\ with two remodelling channels}
\author{Stefano S. Turzi\corref{cor1}}
\ead{stefano.turzi@polimi.it}

\cortext[cor1]{Corresponding author}

\affiliation{organization={Dipartimento di Matematica, Politecnico di Milano},
	addressline={\\Piazza Leonardo da Vinci 32},
	postcode={20133},
	city={Milano},
	country={Italy}}

\begin{abstract}
We develop a continuum remodelling framework suited to both active nematic fluids and biological solids, accounting for chemical energy consumption. The model comprises two remodelling channels, only one of which is coupled to chemical power. Opposing internal remodelling rates can therefore sustain an elastic stress under isometric conditions, with positive chemical power consumption even when the net remodelling rate vanishes. A transient-network description provides a microscopic interpretation of the two channels in terms of connector renewal and non-affine motion of the attachment sites. Comparing the second-moment balance with the continuum law identifies the remodelling currents and the active driving force. We apply the model to a force-controlled creep test with delayed motor activation, distinguishing reduced creep from actual shortening and quantifying the associated chemical expenditure.
\end{abstract}

\end{frontmatter}

\section{Introduction}\label{sec:intro}
Living soft materials convert chemical free energy into forces, motion and changes of their internal structure.
A network may shorten against a load, relax after deformation, or maintain tension at a fixed length.
The last case makes the distinction between mechanical work and chemical expenditure particularly clear: during an isometric contraction, external mechanical power vanishes while molecular motors continue to cycle.
A muscle holding a weight is a familiar example.

From a modelling perspective, viscoelastic fluids and relaxing solids share much of the same transient mechanics.
The ratio between a relaxation time $\tau_{\mathrm{rel}}$ and a characteristic time of deformation $\tau_{\mathrm{def}}$, the Deborah number $\mathrm{De}=\tau_{\mathrm{rel}}/\tau_{\mathrm{def}}$, determines whether a relaxing network responds more like a fluid or an elastic solid on that time scale \citep{reiner}.
A common theoretical framework should describe this change of response while maintaining the correct energy balance and nonnegative entropy production.
A non-relaxing elastic contribution is additionally needed when a material has a finite equilibrium stiffness.

Continuum models for dense fluid suspensions, based on liquid-crystal theory, commonly introduce activity through an additive stress,
\begin{equation}\label{eq:standard-stress}
	\Tact=-\zeta\dmu\,\QQ,
\end{equation}
where $\QQ$ is the symmetric, traceless nematic order tensor and $\dmu>0$ is the chemical affinity of ATP hydrolysis, namely the free energy released per reaction.
For this stress convention, the material coefficient $\zeta$ is positive for extensile activity and negative for contractile activity.
Force-dipole arguments give a microscopic basis for this tensorial structure in active suspensions \citep{simha}.
The resulting theories successfully describe collective flows, active turbulence and defect dynamics \citep{kruse,doost2017,giomi2014}.
%Their extension to load-bearing biological networks also requires an explicit account of chemical power.
However, prescribing an active stress does not by itself specify the irreversible internal processes through which chemical energy is consumed.
Extending such a description to load-bearing active solids also requires an account of elastic storage and the chemical expenditure associated with sustaining stress.

To clarify the first point, consider, for example, the reduced dissipation per unit volume,
\begin{equation}\label{eq:intro-dissipation}
	\delta=\TT^{\mathrm{ne}}\cdot\DD+r\dmu\geq0,
	\qquad \DD=\tfrac12\big(\nabla_x\vv+(\nabla_x\vv)^{\mathsf T}\big).
\end{equation}
Here $\TT^{\mathrm{ne}}$ is the part of the stress not obtained from the free energy, $\vv$ is the macroscopic velocity field, $\DD$ is the rate-of-deformation tensor, and $r$ is the net ATP hydrolysis rate per unit volume and time.\footnote{For clarity, this illustration omits the orientational term $\mathbf H\cdot\QQ^{\diamond}$ present in full nematodynamics after the reversible orientational stresses have been separated. Here $\mathbf H$ is the molecular field and $\QQ^{\diamond}=\dot\QQ-\mathbf W\QQ+\QQ\mathbf W$, with $\mathbf W=(\nabla_x\vv-(\nabla_x\vv)^{\mathsf T})/2$, is the corotational rate. For simplicity, orientational order is prescribed in the present analysis.}
A standard reciprocal pair is
\begin{equation}\label{eq:standard-pair}
	\TT^{\mathrm{ne}}=2\eta\DD-\zeta\dmu\,\QQ,
	\qquad r=\zeta\QQ\cdot\DD+\Lambda\dmu,
	\qquad \eta,\Lambda\geq0.
\end{equation}
The viscous stress is odd under reversal of the velocities and contributes irreversibly to dissipation.
The active stress is even at fixed $\QQ$ and affinity; in this constitutive pair its chemomechanical coupling is reactive.
Indeed, substitution into \eqref{eq:intro-dissipation} cancels the cross-terms and gives \citep{brand,kruse}
\begin{equation}\label{eq:intro-positive}
	\delta=2\eta|\DD|^2+\Lambda(\dmu)^2\geq0.
\end{equation}
To isolate this coupling, set $\Lambda=0$ in the comparison and denote its chemical rate by $r^{\mathrm R}=\zeta\QQ\cdot\DD$.
At fixed $\QQ$ and $\dmu$, reversal of the velocities (time-reversal) gives
\begin{equation}\label{eq:reversed-reaction}
	r^{\mathrm R}(-\DD)=-r^{\mathrm R}(\DD).
\end{equation}
Thus the same coupling converts chemical energy into mechanical work in one direction and mechanical work into chemical energy in the reversed motion.
Its contribution cancels from dissipation and does not resolve the irreversible internal processes of molecular motors.

The distinction sought here is a different response to the same reversal: at a fixed internal state and chemical affinity, the constitutive chemical rate associated with active remodelling remains unchanged. A state consuming fuel therefore does not become fuel-producing merely by reversing the velocities.
%The rate required by a time-reversed chemical trajectory would instead change sign; that reversed trajectory consequently fails to satisfy the same constitutive law.
Section~\ref{sec:continuum} makes this dissipative character explicit, without an additional uncoupled chemical loss \citep{brand2018}.
In a biological network, chemical power can be transferred to internal mechanics and subsequently dissipated even when the external mechanical power is zero.
An explicit description of these processes is therefore needed to account for the expenditure required to sustain an isometric load.

The present model develops two ideas.
First, chemical driving contributes to internal remodelling, represented by an evolving reference metric.
This interpretation connects short-time elasticity with long-time rearrangement and has already been used for active relaxing solids and viscoelastic nematics \citep{turzi2017,turzi2023}.
We extend it by distinguishing two remodelling channels: one receives chemical power, while the other dissipates stored mechanical energy without receiving ATP power.
The net remodelling rate can vanish when their contributions balance, even though chemical consumption remains positive.
The distinction is made at the level of rates, without assigning separate accumulated strains or elastic states to the channels.

Second, a transient-network description supplies possible microscopic mechanisms for these rates.
At the continuum level their specification is phenomenological and must be completed by constitutive laws.
Attachment and detachment of load-bearing strands, and relative motion of their attachment sites, provide candidate microscopic interpretations \citep{vernerey,wagner2021,vernerey2024}.
We first derive a population balance with an unspecified configurational current, and then close the sliding motion using mechanical forces and effective diffusion.
This separates the kinematic origin of the two rates from the constitutive assumptions used to calculate them.

This approach is compatible with descriptions of actomyosin networks in which turnover and motor motion sustain tension in a steady shape \citep{etienne,oriola}.
It complements cross-bridge models \citep{huxley} and thermodynamic treatments of muscle contraction \citep{stalhand,kimmig} by resolving maintenance expenditure through two tensorial internal currents.

We focus on the remodelling equation, its active driving force and their physical interpretation.
A complete boundary-value problem also requires mass balance, momentum balance and, when orientational order is allowed to evolve, an equation for $\QQ$, together with boundary and initial conditions.
This choice keeps the presentation simple and makes the main consequences of the proposed mechanisms explicit.
Section~\ref{sec:continuum} presents the continuum construction.
Section~\ref{sec:network} develops its kinetic interpretation; Section~\ref{sec:numerics} discusses a force-controlled activation experiment.

%%%%%%%%%%%%%%%%%%%%%%%%%%%%%%%%%%%%%%%%%

\section{A continuum framework}\label{sec:continuum}

Let $\FF$ be the deformation gradient and $\GG$ a positive-definite referential metric describing the local relaxed configuration.
The elastic conformation tensor is
\begin{equation}\label{eq:metric-state}
	\B=\FF\GG^{-1}\FF^{\mathsf T}.
\end{equation}
In mathematical terms, $\B$ is the push-forward of the contravariant tensor $\GG^{-1}$ associated with the reference metric $\GG$.
The evolution of that metric describes internal material remodelling.
An equivalent formulation uses the multiplicative decomposition $\FF=\FF_e\FF_o$, with
\begin{equation}\label{eq:multiplicative}
	\B=\FF_e\FF_e^{\mathsf T},\qquad \GG=\FF_o^{\mathsf T}\FF_o.
\end{equation}
The factor $\FF_o$ is determined only up to a local rotation: for any $\mathbf R\in\mathrm{SO}(3)$, one may choose $\FF_o=\mathbf R\GG^{1/2}$ and $\FF_e=\FF\GG^{-1/2}\mathbf R^{\mathsf T}$.
The metric formulation retains the elastic state without introducing this additional rotation freedom \citep{lucci2026}.
We write a superposed dot for the material derivative, $\dot h=\partial_t h+\vv\cdot\nabla_x h$, where $\vv$ is the material velocity.
Since $\dot\FF=(\nabla_x\vv)\FF$, differentiation of \eqref{eq:metric-state} gives
\begin{equation}\label{eq:metric-rate}
	\B\cv:=\dot\B-(\nabla_x\vv)\B-\B(\nabla_x\vv)^{\mathsf T}
	=\FF\,\dot{\overline{\GG^{-1}}}\,\FF^{\mathsf T}.
\end{equation}
Thus the upper-convected derivative is the part of the conformation rate that changes the relaxed configuration, after removing affine rotation and stretching.
The rate $\B\cv$ therefore provides a kinematic measure of net remodelling: \eqref{eq:metric-rate} shows that $\B\cv$ vanishes if and only if $\dot{\overline{\GG^{-1}}}=0$, that is, when the reference metric is stationary.

Let $\psi(\B,\LL)$ be the specific free energy, per unit mass, of the relaxing network.
The shape tensor $\LL$ describes its natural conformation, as in nematic elastomers \citep{warner}.
For example, one may kinematically couple natural strain to orientational nematic order by positing $\LL=\exp(b\QQ)$, where $b$ is a dimensionless material coupling coefficient.
For simplicity, the order tensor $\QQ$, and hence its director and $\LL$, are prescribed and fixed: $\dot\QQ=0$ and $\dot\LL=0$.
This assumption isolates the evolution of $\B$ and the microscopic interpretation of its active contribution.
A theory with evolving orientational order must also include the energetic rate and balance associated with $\QQ$ \citep{turzi2016,turzi2023}.

We use the tensor inner product induced by the reference metric \citep{lucci2026}, written in spatial components as
\begin{equation}\label{eq:metric-pair}
	\ip{\mathbf X}{\mathbf Y}
	=\tr(\B^{-1}\mathbf X\B^{-1}\mathbf Y),\qquad
	\normB{\mathbf X}^2=\ip{\mathbf X}{\mathbf X}.
\end{equation}
The differential identity $\dd\B^{-1}=-\B^{-1}(\dd\B)\B^{-1}$ implies
\begin{equation}\label{eq:elastic-force}
	\frac{\partial\psi}{\partial\B^{-1}}
	=-\B\frac{\partial\psi}{\partial\B}\B,
	\qquad
	-\rho\frac{\partial\psi}{\partial\B}\cdot \mathbf J
	=\ip{\fm}{\mathbf J}.
\end{equation}
Here $\rho$ is the mass density, satisfying $\dot\rho+\rho\operatorname{div}_x\vv=0$.
The time-derivative of the free energy consequently reads
\begin{equation}\label{eq:energy-rate}
	\rho\dot\psi=\rho\frac{\partial\psi}{\partial\B} \cdot \dot\B = 2\rho\frac{\partial\psi}{\partial\B}\B \cdot \nabla_x\vv
	-\ip{\fm}{\B\cv}.
\end{equation}
For non-coaxial $\LL$ and $\B$, this stress need not be symmetric; the full orientational theory supplies the associated torque balance \citep{turzi2016}.

A non-relaxing elastic contribution can be added when the material contains a scaffold that retains an equilibrium stiffness.
We omit that contribution here to concentrate on the relaxing network.

\subsection{Two remodelling channels}

We decompose the remodelling rate as
\begin{equation}\label{eq:split}
	\B\cv=\Jt+\Js.
\end{equation}
At this stage the subscripts label two phenomenological contributions, not two specified microscopic mechanisms.
The $t$ channel does not receive chemical power in the model, whereas the $s$ channel is coupled to molecular motors.
The latter can still contain passive relaxation: switching off the motor drive removes its chemical forcing, but need not remove its ability to dissipate elastic energy.

The decomposition is made at the level of rates.
We do not assign separate elastic states or accumulated remodelling strains to its two terms.
This distinction allows opposing contributions to remain nonzero when $\B\cv=0$.

With $r$ and $\dmu$ defined as in the Introduction, we adopt the chemical-power closure
\begin{equation}\label{eq:chemical-power}
	r\dmu=\ip{\Ta}{\Js}+r_0\dmu.
\end{equation}
The tensor $\Ta$ is introduced phenomenologically as the generalised active force conjugate to $\Js$; a kinetic interpretation is developed in Section~\ref{sec:closure}.
The power $P_a=\ip{\Ta}{\Js}$ is the part of the chemical power transferred to mechanical remodelling.
The remaining term accounts for expenditure not transferred to that resolved motion, for example through chemical losses ultimately released as heat.
We require $r_0\dmu\geq0$; a simple choice is $r_0=\Lambda\dmu$, with $\Lambda\geq0$.
Equation~\eqref{eq:chemical-power} is a constitutive energetic assumption.
A more detailed chemical model is needed to resolve individual motor states and ATP stoichiometry \citep{seifert,kimmig}.

To derive a thermodynamically consistent evolution equation for $\B$ that distinguishes the contributions of the two remodelling channels, we use the isothermal dissipation inequality as a guiding principle \citep{gurtin}.
For every material part $\mathcal P_t$, the isothermal free-energy imbalance takes the integral form
\begin{equation}\label{eq:integral-dissipation}
	\mathcal W_{\mathrm{ext}}(\mathcal P_t)
	-\dot{\mathcal K}(\mathcal P_t)
	-\dot{\mathcal F}(\mathcal P_t) \geq 0.
\end{equation}
The kinetic and free energies are
\begin{equation}\label{eq:integral-energies}
	\mathcal K(\mathcal P_t)=\int_{\mathcal P_t}\frac12\rho|\vv|^2\,\dd V,
	\qquad
	\mathcal F(\mathcal P_t)=\int_{\mathcal P_t}\rho\psi\,\dd V.
\end{equation}
The supplied power includes mechanical loading and the chemical free energy provided by the fuel reservoirs:
\begin{equation}\label{eq:external-power}
	\mathcal W_{\mathrm{ext}}(\mathcal P_t)
	=\int_{\partial\mathcal P_t}(\TT\mathbf n)\cdot\vv\,\dd A
	+\int_{\mathcal P_t}\rho\mathbf b\cdot\vv\,\dd V
	+\int_{\mathcal P_t}r\dmu\,\dd V,
\end{equation}
where $\mathbf b$ is body force per unit mass and $\mathbf n$ the outward normal.
The free energy $\psi$ describes the material; the fuel supply is accounted for by $r\dmu$.
Mass balance and the momentum equation $\rho\dot\vv=\operatorname{div}_x\TT+\rho\mathbf b$ give
\begin{equation}\label{eq:power-localisation}
	\mathcal W_{\mathrm{ext}}(\mathcal P_t)-\dot{\mathcal K}(\mathcal P_t)
	=\int_{\mathcal P_t}(\TT\cdot\nabla_x\vv+r\dmu)\,\dd V, \qquad
	\dot{\mathcal F}(\mathcal P_t)
	=\int_{\mathcal P_t}\rho\dot\psi\,\dd V.
\end{equation}
Since the part is arbitrary, \eqref{eq:integral-dissipation} localises to
\begin{equation}\label{eq:second-law}
	\delta=\TT\cdot\nabla_x\vv-\rho\dot\psi+r\dmu\geq0.
\end{equation}
The transport of mass is already included in this expression through the use of specific energy.
Using \eqref{eq:energy-rate} gives the reduced form
\begin{equation}\label{eq:mechanical-reduction}
	\delta=\left(\TT-2\rho\frac{\partial\psi}{\partial\B}\B\right)\cdot\nabla_x\vv
	+\ip{\fm}{\B\cv}+r\dmu.
\end{equation}
We assume that mechanical dissipation arises entirely from remodelling.
Accordingly, the first term in \eqref{eq:mechanical-reduction} is taken to vanish, and we set $\TT=2\rho\frac{\partial\psi}{\partial\B}\B$ \footnote{
	For an incompressible material one adds the reaction pressure, $\TT=-\pi\Id+\Te$, whose power vanishes because $\operatorname{div}_x\vv=0$.}.
This assumption still permits a viscous response: fast relaxation of the internal elastic state recovers the usual fluid behaviour, including Leslie-type nematic viscosity in an orientation-resolved extension \citep{turzi2016,turzi2017}.
Substitution of \eqref{eq:split} and \eqref{eq:chemical-power} now yields
\begin{equation}\label{eq:reduced-dissipation}
	\delta=\ip{\fm}{\Jt}
	+\ip{\Ta+\fm}{\Js}+r_0\dmu\geq0.
\end{equation}
The forces conjugate to $\Jt$ and $\Js$ are therefore $\fm$ and $\Ta+\fm$.
Chemical driving contributes only to the second force.

A sufficient constitutive choice, based on linear relations between forces and fluxes, is
\begin{equation}\label{eq:flux-laws}
	\Jt=\MM_t\!\left[\fm\right],\qquad
	\Js=\MM_s\!\left[\Ta+\fm\right],
\end{equation}
where $\MM_t$ and $\MM_s$ are linear operators on symmetric second-rank tensors, self-adjoint and positive definite in \eqref{eq:metric-pair}.
Substitution guarantees nonnegative dissipation by construction:
\begin{equation}\label{eq:positive-dissipation}
	\begin{aligned}
		\delta={}&\ip{\fm}{\MM_t\!\left[\fm\right]}\\
		&+\ip{\Ta+\fm}{\MM_s\!\left[\Ta+\fm\right]}+r_0\dmu\geq0.
	\end{aligned}
\end{equation}
Therefore, the resulting evolution equation is
\begin{equation}\label{eq:general-continuum}
	\B\cv=(\MM_t+\MM_s)\!\left[\fm\right]+\MM_s[\Ta].
\end{equation}
The model is closed once $\psi$, the mobility tensors, $\MM_t$ $\MM_s$, and $\Ta$ are chosen, together with the balances of mass and momentum.
For evolving nematic order, the balance for $\QQ$ must also be supplied \citep{turzi2016,turzi2023}.
A viscous response can emerge through remodelling, without a separate viscous stress.

For example, the simplest mobilities are scalar multiples of the identity operator $\II$ on symmetric tensors:
\begin{equation}\label{eq:scalar-mobilities}
	\MM_t=\frac{\II}{\eta_t},\qquad
	\MM_s=\frac{\II}{\eta_s},\qquad \eta_t,\eta_s>0.
\end{equation}
In this case, \eqref{eq:general-continuum} becomes
\begin{equation}\label{eq:scalar-general}
	\B\cv=\left(\frac1{\eta_t}+\frac1{\eta_s}\right)\fm+\frac{\Ta}{\eta_s}.
\end{equation}
The positive coefficients $\eta_t$ and $\eta_s$ have the dimensions of viscosity.
	
	The time-reversal argument can be stated directly at a fixed internal state. Near chemical equilibrium, take $\Ta=\dmu\Actensor$ and $r_0=\Lambda\dmu$.
	Set $r_0=0$ for this purpose and retain $\Ta=\dmu\Actensor$.
	Equations~\eqref{eq:chemical-power} and~\eqref{eq:flux-laws} give the full constitutive chemical rate,
	\begin{equation}\label{eq:chemical-rate-remodelling}
		\begin{aligned}
			r&=\ip{\Actensor}{\MM_s\!\left[\fm+\dmu\Actensor\right]}\\
			&=\ip{\Actensor}{\MM_s\!\left[\fm\right]}
			+\dmu\ip{\Actensor}{\MM_s[\Actensor]}.
		\end{aligned}
	\end{equation}
	Assume that $\Actensor$ and $\MM_s$ depend only on time-even state variables, as in the present model.
	Compare the motion with its reverse at the same $\B$, $\LL$, $\rho$ and $\dmu$.
	These quantities, the elastic derivative and the metric product are unchanged, whereas the velocities and their gradients reverse.
	Both terms on the right-hand side of \eqref{eq:chemical-rate-remodelling}, including the elastic cross-term, therefore retain their values.
	The active coupling is therefore irreversible in this constitutive sense: a fuel-consuming state does not become fuel-producing merely by reversing the velocities.
	This differs from the reactive coupling associated with $\Tact$ in the example discussed in the Introduction.

	\subsection{The neo-Hookean case}
	
	An instructive specialisation is the neo-Hookean energy used in finite elasticity and nematic-elastomer theory \citep{warner}:
	\begin{equation}\label{eq:elastic-energy}
		\psi=\frac\mu2\left[\tr(\LL^{-1}\B - \Id)-\log\det(\LL^{-1}\B)\right],
		\qquad \mu>0.
	\end{equation}
	Here $\mu$ is a specific elastic-energy scale; the shear modulus per unit current volume is $\rho\mu$, constant in the incompressible examples.
	The energy is nonnegative and is minimised at $\B=\LL$.
	Its derivatives and elastic stress are
	\begin{equation}\label{eq:special-forces}
		\begin{aligned}
			\rho\frac{\partial\psi}{\partial\B}&=\frac{\rho\mu}{2}(\LL^{-1}-\B^{-1}),\\
			\fm&=\frac{\rho\mu}{2}\B(\Id-\LL^{-1}\B),\qquad
			\TT=\rho\mu(\LL^{-1}\B-\Id).
		\end{aligned}
	\end{equation}
	Introduce the positive relaxation times
	\begin{equation}\label{eq:relaxation-times}
		\eta_t=\frac{\rho\mu\tau_t}{2},\qquad \eta_s=\frac{\rho\mu\tau_s}{2},\qquad
		\frac1\teff=\frac{1}{\tau_t}+\frac1{\tau_s}.
	\end{equation}
	The scalar laws \eqref{eq:flux-laws} become
	\begin{subequations}\label{eq:scalar-fluxes}
		\begin{align}
			\Jt&=\frac{1}{\tau_t} \B(\Id-\LL^{-1}\B),\label{eq:continuum-turnover}\\
			\Js&=\frac{1}{\tau_s} \B(\Id-\LL^{-1}\B)+\frac{2}{\rho\mu\tau_s}\,\Ta.
			\label{eq:continuum-sliding}
		\end{align}
	\end{subequations}
	Their sum gives the explicit conformation equation
	\begin{equation}\label{eq:neo-evolution}
		\B\cv=\frac1\teff\B(\Id-\LL^{-1}\B)+\frac{2}{\rho\mu\tau_s}\,\Ta.
	\end{equation}
	The quadratic turnover law \eqref{eq:continuum-turnover} is an admissible constitutive choice.
	Section~\ref{sec:comparison} establishes which part of this specialisation is obtained from complete connector renewal.
	
	\subsection{Chemical power consumption}\label{sec:maintenance}
	
	The total chemical consumption per unit volume and time is $r\dmu=P_a+r_0\dmu$.
	To determine its molecular contribution $P_a:=\ip{\Ta}{\Js}$, consider a stationary isometric state: $\vv=0$ and $\B\cv=0$.
	Chemical energy may still be consumed to maintain this stationary state, despite the absence of macroscopic motion and net remodelling.
	Indeed, the two rates need only balance, rather than vanish separately:
	\begin{equation}\label{eq:stationary-circulation}
		\Jt=-\Js,\qquad
		\MM_t\!\left[\fm\right]
		=-\MM_s\!\left[\Ta+\fm\right].
	\end{equation}
	At that state, the elastic derivative is therefore
	\begin{equation}\label{eq:stationary-force}
		\fm=-(\MM_t+\MM_s)^{-1}\MM_s[\Ta].
	\end{equation}
	Using $\Js=-\Jt$, the molecular power consumption follows directly:
	\begin{equation}\label{eq:series-mobility}
		\begin{aligned}
			P_a&=-\ip{\Ta}{\MM_t\!\left[\fm\right]} =\ip{\Ta}{\MM_t(\MM_t+\MM_s)^{-1}\MM_s[\Ta]}\\
			&=\ip{\Ta}{(\MM_t^{-1}+\MM_s^{-1})^{-1}[\Ta]}\geq0.
		\end{aligned}
	\end{equation}
	The last identity does not require commuting mobilities.
	The inverse sum is positive definite in the metric product, so the power is strictly positive for nonzero $\Ta$.
	It has the dimensions of stress divided by time, as required for a power density.
	For scalar mobilities,
	\begin{equation}\label{eq:maintenance-scalar}
		\fm=-\frac{\eta_t}{\eta_t+\eta_s}\Ta,\qquad
		P_a=\frac{\normB{\Ta}^2}{\eta_t+\eta_s}
		=\frac{\eta_t+\eta_s}{\eta_t^2}\normB{\fm}^2.
	\end{equation}
	Maintaining a nonzero elastic force therefore costs positive power when both remodelling channels have positive mobility.
	The source of this cost is the circulation between opposing internal rates, while the deformation, conformation and stored energy remain stationary.
	If the chemically uncoupled channel is absent, this circulation can stop at mechanical stall; a separate chemical pathway can still contribute $r_0\dmu$.

%%%%%%%%%%%%%%%%%%%%%%%%%%%%%%%%%%%%%%%%%%%%%%%%%%%%%%
\section{A transient-network interpretation}\label{sec:network}

The continuum theory distinguishes $\Jt$ and $\Js$ by their roles in chemical power, but does not identify their microscopic mechanisms or determine $\Ta$.
We now construct one possible interpretation using transient connectors between attachment sites in a network \citep{vernerey,vernerey2024}.
The description of stress relaxation through the breaking and reformation of network junctions goes back to \citet{greentobolsky} and was developed into a transient-network theory by \citet{tanakaedwards}.
More recently, \citet{meng2016} related cross-link dynamics to an evolving elastic reference state and analysed relaxation and plastic deformation in uniaxial tests.
Population balances also underlie kinetic theories of active suspensions \citep{saintillan2015}; the microscopic variables here describe network connectors.

In this microscopic description, we associate $\Jt$ with connector replacement and $\Js$ with non-affine motion of the connector attachment sites, such as sliding along network filaments.
The force driving that motion will be specified in Section~\ref{sec:closure}.
Here the transport velocity and the renewal operator are introduced separately, before either is closed constitutively.

\subsection{Connector statistics and the general kinetic balance}

Choose a fixed microscopic length $\ell_0$ and use the dimensionless end-to-end vector
\begin{equation}\label{eq:dimensionless-r}
	\rr=\frac{\widehat{\rr}}{\ell_0},
\end{equation}
where $\widehat{\rr}$ is the physical connector.
The number density $f(\xx,\rr,t)$ is defined so that $f(\xx,\rr,t)\,\dd\xx\dd\rr$ counts connectors whose centres and conformations lie in the corresponding position--conformation volume.
The concentration and the conditional probability density are
\begin{equation}\label{eq:fcp}
	\begin{aligned}
		c(\xx,t)&=\int_{\mathbb R^3}f(\xx,\rr,t)\,\dd\rr,\\
		p(\xx,\rr,t)&=\frac{f(\xx,\rr,t)}{c(\xx,t)},\qquad
		\int_{\mathbb R^3}p(\xx,\rr,t)\,\dd\rr=1.
	\end{aligned}
\end{equation}
Here $c>0$, and $p$ describes the connector conformation conditional on its centre being at $\xx$ at time $t$.
We identify the continuum conformation with its second moment,
\begin{equation}\label{eq:second-moment}
	\B(\xx,t)=\int_{\mathbb R^3}(\rr\otimes\rr)p(\xx,\rr,t)\,\dd\rr=\langle\rr\otimes\rr\rangle.
\end{equation}
This is a population statistic, as in polymer kinetic theory.
We consider a centred population, consistent with apolar initial data and the linear drift introduced below.

The prescribed natural distribution is a centred Gaussian with covariance $\LL$:
\begin{equation}\label{eq:gaussian-natural}
	p_0(\xx,\rr,t)=\frac{\exp[-\rr\cdot\LL^{-1}\rr/2]}{(2\pi)^{3/2}\sqrt{\det\LL}},
\end{equation}
where $\LL=\LL(\xx,t)$ is evaluated at the same material point.
Its normalisation and moments are
\begin{equation}\label{eq:natural-statistics}
	\int_{\mathbb R^3}p_0(\xx,\rr,t)\,\dd\rr=1,\qquad
	\int_{\mathbb R^3}\rr p_0(\xx,\rr,t)\,\dd\rr=0,\qquad
	\int_{\mathbb R^3}(\rr\otimes\rr)p_0(\xx,\rr,t)\,\dd\rr=\LL.
\end{equation}

\begin{figure}[htbp]
	\centering
	\begin{tikzpicture}[>=Latex,scale=.94, every node/.style={font=\small}]
		\definecolor{netblue}{RGB}{0,101,168}
		\definecolor{netorange}{RGB}{189,101,28}
		\node[anchor=west,font=\bfseries\small] at (-.5,3.05) {(a) Complete renewal};
		\draw[gray,densely dashed,line width=1.2pt] (0,.2)--(1.5,1.8);
		\fill[gray] (0,.2) circle (2.5pt);\fill[gray] (1.5,1.8) circle (2.5pt);
		\node[left] at (.4,1.1) {$\rr'$};
		\draw[->,thick] (1.8,.95)--(2.8,.95) node[midway,above] {$\nu$};
		\draw[netblue,line width=1.2pt] (3.1,.55)--(4.65,1.25);
		\fill[netblue] (3.1,.55) circle (3pt);\fill[netblue] (4.65,1.25) circle (3pt);
		\node[above] at (3.9,1.15) {$\rr\sim p_0$};
		\node[align=center] at (2.1,-1.2) {Renewal: $\nu(p_0-p)$};
		\begin{scope}[xshift=7cm]
			\node[anchor=west,font=\bfseries\small] at (-.5,3.05) {(b) Non-affine endpoint motion};
			\draw[line width=2pt,gray!60] (-.4,.1)--(4.8,.1);
			\draw[line width=2pt,gray!60] (-.4,1.8)--(4.8,1.8);
			\coordinate (A) at (.8,.1);\coordinate (B) at (3.5,1.8);
			\draw[netblue,line width=1.2pt] (A)--(B);
			\fill[netblue] (A) circle (3pt);\fill[netblue] (B) circle (3pt);
			\node[below left] at (A) {$A$};\node[above right] at (B) {$B$};
			\draw[->,netorange,thick] (.9,-.3)--(1.9,-.3) node[midway,below] {$\mathbf u_A$};
			\draw[->,netorange,thick] (3.4,2.15)--(2.4,2.15) node[midway,above] {$\mathbf u_B$};
			\draw[->,netblue] (1.2,.7)--(2.8,1.7) node[pos=0.3,above,sloped] {$\rr=\widehat{\rr}/\ell_0$};
			\node[align=center] at (2.2,-1.2) {Sliding current: $p\ww$};
		\end{scope}
	\end{tikzpicture}
	\caption{A possible microscopic separation of the remodelling mechanisms.
		Affine advection of the network is common to both panels and is omitted from the drawing.
		Panel (a) represents ATP-independent structural renewal in the present model.
		The endpoint velocities in (b) indicate deterministic relative motion; when fluctuations are included, $\ww$ denotes the probability-current velocity, not a differentiable connector trajectory.}
	\label{fig:mechanisms}
\end{figure}
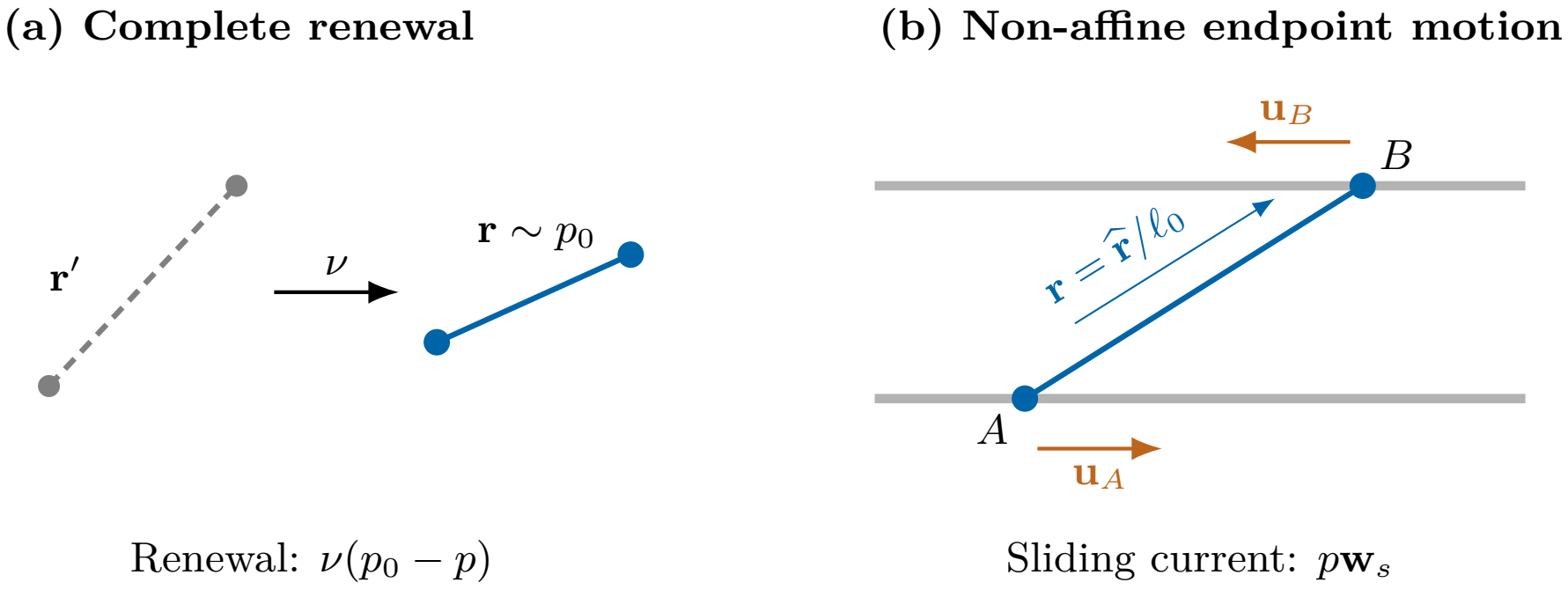

The connector centre moves with the material velocity $\vv(\xx,t)$.
For deterministic conformation transport, conservation of connector number would give
\begin{equation}\label{eq:number-transport}
	\partial_t f+\operatorname{div}_x(f\vv)+\operatorname{div}_r(f\dot\rr)=0.
\end{equation}
For affine motion, $\rr=\FF\mathbf R$, with a fixed dimensionless referential connector $\mathbf R$.
Hence
\begin{equation}\label{eq:affine-connector}
	\dot\rr=\dot\FF\mathbf R=(\nabla_x\vv)\FF\mathbf R=(\nabla_x\vv)\rr.
\end{equation}
We extend this transport in two ways (Fig.~\ref{fig:mechanisms}):
an additional non-affine velocity $\ww$ describes motion of the
attachment sites, while an operator $\mathcal C[f]$ describes
connector replacement.
Thus, we posit
\begin{equation}\label{eq:unspecified-current}
	\dot\rr=(\nabla_x\vv)\rr+\ww,
\end{equation}
and the general kinetic balance is
\begin{equation}\label{eq:general-kinetic}
	\partial_t f+\operatorname{div}_x(f\vv)
	+\operatorname{div}_r\!\bigg[((\nabla_x\vv)\rr+\ww)f\bigg]=\mathcal C[f].
\end{equation}
The two divergences transport the population in physical and conformation space, respectively.
No constitutive choice for $\ww$ or $\mathcal C$ is needed for this balance.
When diffusion is included, $\ww$ is understood as the probability-current velocity, $\jj/p$ where $p>0$.
It then represents transport of the distribution, rather than a derivative of an individual stochastic trajectory.
The connector vector already contains both length and orientation.
Unlike kinetic descriptions of rigid elongated swimmers \citep{saintillan2015}, we introduce no independent angular variable or separate rotational-diffusion operator.
Flow-induced rotation and orientation changes due to configurational diffusion are contained in the dynamics of $\rr$ itself.
This is a choice of microscopic degrees of freedom, independent of whether rotational inertia is negligible.

\FloatBarrier

\subsection{First remodelling channel: one-to-one connector renewal}

The first mechanism we consider is structural renewal: each connector is replaced at a constant rate $\nu$ by a new connector drawn from the prescribed natural distribution $p_0$.
In the present model, this mechanism receives no ATP power and therefore represents the chemically uncoupled channel $\Jt$.
The replacement conformation is independent of the extension of the removed connector.
The renewal times form a Poisson process: during a short interval $\Delta t$, the probabilities of one event and no event are $\nu\Delta t+o(\Delta t)$ and $1-\nu\Delta t+o(\Delta t)$, while two or more events have probability $o(\Delta t)$.

To derive the replacement operator, consider renewal alone at a fixed material point, temporarily omitting transport.
The total concentration at this point is $c(\xx,t)$, defined by \eqref{eq:fcp}; renewal alone leaves it unchanged.
The density after a small time-interval $\Delta t$ is
\begin{equation}\label{eq:poisson-renewal}
	\begin{aligned}
		f(\xx,\rr,t+\Delta t)={}&(1-\nu\Delta t)f(\xx,\rr,t)\\
		&+\nu\Delta t\,c(\xx,t)p_0(\xx,\rr,t)+o(\Delta t).
	\end{aligned}
\end{equation}
The first term counts surviving connectors; the second redistributes the replaced population according to $p_0$.
Subtracting $f(\xx,\rr,t)$, dividing by $\Delta t$ and taking the limit gives
\begin{equation}\label{eq:renewal-operator}
	\mathcal C[f]=\nu\big(c p_0-f\big),\qquad
	\int_{\mathbb R^3}\mathcal C[f]\,\dd\rr=\nu(c-c)=0.
\end{equation}
Thus renewal conserves the local connector number.
This is a relaxation operator of BGK type \citep{bgk}: the analogy concerns relaxation towards a prescribed distribution.

Substitution into \eqref{eq:general-kinetic} gives
\begin{equation}\label{eq:f-balance}
	\partial_t f+\operatorname{div}_x(f\vv)
	+\operatorname{div}_r\!\big[((\nabla_x\vv)\rr+\ww)f\big]
	=\nu(c p_0-f).
\end{equation}
Assuming that the conformation current vanishes at infinity, integration yields
\begin{equation}\label{eq:c-balance}
	\partial_t c+\operatorname{div}_x(c\vv)=0,
	\qquad \dot c+c\operatorname{div}_x\vv=0.
\end{equation}
Renewal does not change $c$ by itself; the local concentration at a fixed spatial point can nevertheless vary through transport.

To obtain the equation for the conditional probability, substitute $f=cp$.
The position terms satisfy
\begin{equation}\label{eq:product-balance}
	\partial_t(cp)+\operatorname{div}_x(c p\vv)
	=c\dot p+p\big[\partial_t c+\operatorname{div}_x(c\vv)\big]
	=c\dot p.
\end{equation}
Since $c$ is independent of $\rr$, division by $c$ gives
\begin{equation}\label{eq:p-kinematic}
	\partial_t p+\vv\cdot\nabla_x p
	+\operatorname{div}_r\!\big[(\nabla_x\vv)\rr \,p+\jj\big]
	=\nu(p_0-p),\qquad \jj=p\ww.
\end{equation}
The source is a gain minus a loss because each removed connector is replaced once.
For normalised $p$ it integrates to zero, and \eqref{eq:p-kinematic} preserves $\int_{\mathbb R^3}p(\xx,\rr,t)\,\dd\rr=1$.

\subsection{Coarse-graining to the continuum description}\label{sec:moments}

The continuum conformation equation is obtained by taking the second moment of the kinetic balance.
Indeed, \eqref{eq:second-moment} identifies this moment with $\B$.
Multiply \eqref{eq:p-kinematic} by $r_i r_j$ and integrate over $\mathbb R^3$.
For the affine current, integration by parts gives
\begin{equation}\label{eq:affine-moment}
	-\int_{\mathbb R^3} r_i r_j\partial_{r_k}\big[(\partial_{x_\ell}v_k)r_\ell p(\xx,\rr,t)\big]\,\dd\rr
	=(\partial_{x_\ell}v_i)B_{e,\ell j}+(\partial_{x_\ell}v_j)B_{e,i\ell}.
\end{equation}
For the non-affine current,
\begin{equation}\label{eq:sliding-moment-general}
	-\int_{\mathbb R^3} r_i r_j\partial_{r_k}j_{s,k}(\xx,\rr,t)\,\dd\rr
	=\int_{\mathbb R^3}\big[r_jj_{s,i}(\xx,\rr,t)+r_ij_{s,j}(\xx,\rr,t)\big]\,\dd\rr.
\end{equation}
The renewal moment is $\nu(\LL-\B)$ by \eqref{eq:natural-statistics}.
Thus the population balance gives the continuum decomposition
\begin{equation}\label{eq:moment-split}
	\B\cv=\Jt+\Js,
\end{equation}
where the kinetic mechanisms identify the remodelling currents as
\begin{equation}\label{eq:moment-currents}
	\begin{aligned}
		\Jt&=\nu(\LL-\B),\\
		\Js&=\int_{\mathbb R^3}\big[\rr\otimes\jj(\xx,\rr,t)+\jj(\xx,\rr,t)\otimes\rr\big]\,\dd\rr\\
		&=\int_{\mathbb R^3}\big[\rr\otimes\ww(\xx,\rr,t)+\ww(\xx,\rr,t)\otimes\rr\big]p(\xx,\rr,t)\,\dd\rr.
	\end{aligned}
\end{equation}
The upper-convected derivative appears because the affine transport supplies exactly $\gradv\B+\B\gradv^{\mathsf T}$.
The $t$ rate measures replacement of the current second moment by the natural one.
The $s$ rate is the symmetric moment of the non-affine conformation current.
Neither result depends on a specified sliding law or a Gaussian closure.

The microscopic construction has therefore supplied candidate mechanisms for the two continuum rates.
It has not yet supplied their active force or a closed formula for $\ww$.
Those require an additional mechanical and statistical model.

\subsection{Overdamped force balance and the relative drift}\label{sec:closure}

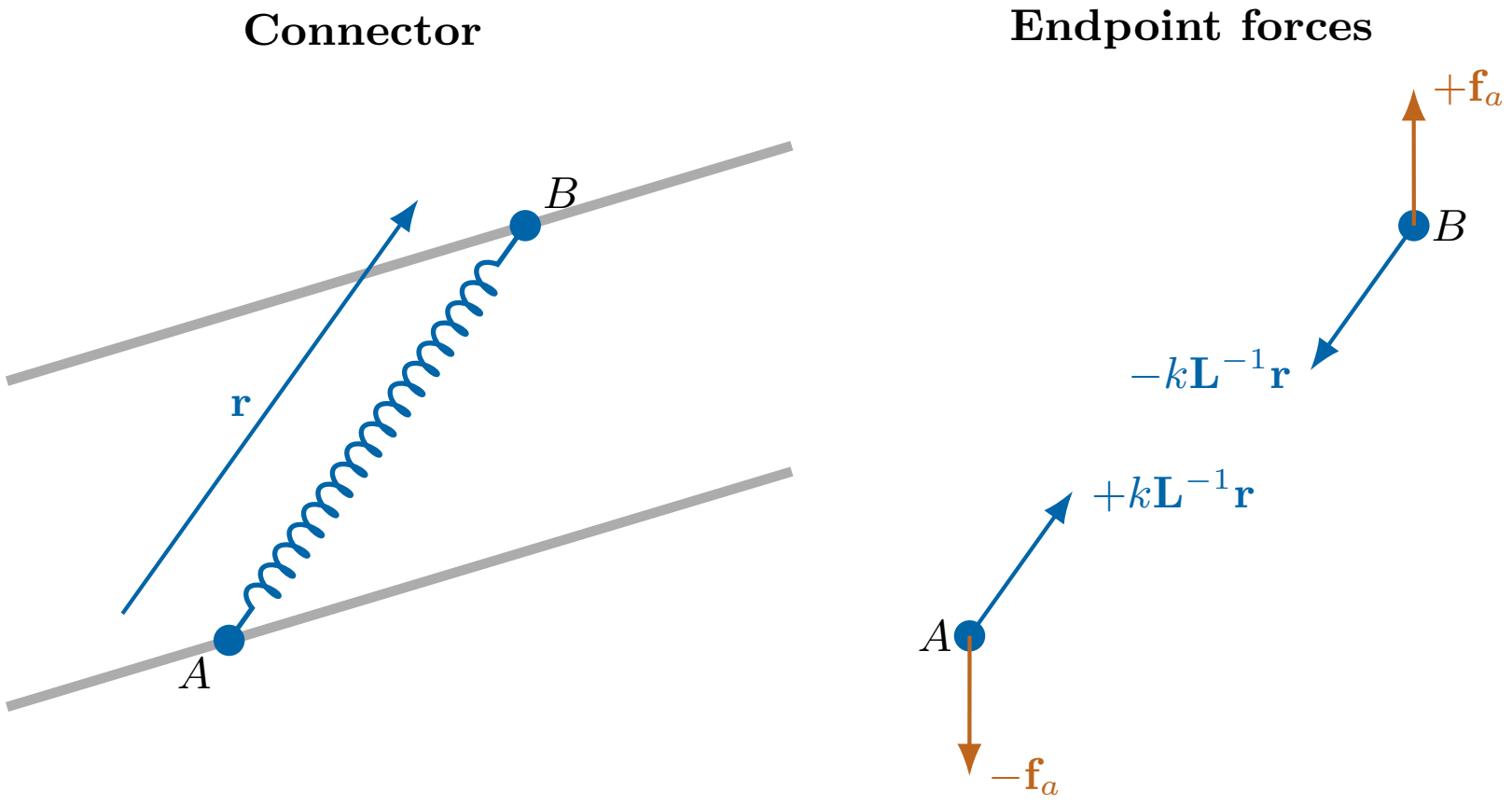
\begin{figure}[htbp]
	\centering
	\begin{tikzpicture}[>=Latex,scale=1.05,every node/.style={font=\small}]
		\definecolor{forceblue}{RGB}{0,101,168}
		\definecolor{forceorange}{RGB}{189,101,28}
		\node[font=\bfseries\small] at (1.9,4.1) {Connector};
		\node[font=\bfseries\small] at (7.5,4.1) {Endpoint forces};
		\draw[gray!65,line width=2pt] (-.5,-.48)--(4.8,1.11);
		\draw[gray!65,line width=2pt] (-.5,1.72)--(4.8,3.31);
		\coordinate (motorA) at (1,-.03);
		\coordinate (motorB) at (3,2.77);
		\draw[forceblue,line width=1pt,decorate,
		decoration={coil,aspect=.45,segment length=5pt,amplitude=3pt,pre length=8pt,post length=8pt}]
		(motorA)--(motorB);
		\fill[forceblue] (motorA) circle (3pt);
		\fill[forceblue] (motorB) circle (3pt);
		\node[below left] at (motorA) {$A$};
		\node[above right] at (motorB) {$B$};
		\draw[->,forceblue,thick] (.28,.15)--(2.28,2.95)
		node[midway,left] {$\rr$};
		\coordinate (forceA) at (6,0);
		\coordinate (forceB) at (9,2.77);
		\fill[forceblue] (forceA) circle (3pt);
		\fill[forceblue] (forceB) circle (3pt);
		\node[left] at (forceA) {$A$};
		\node[right] at (forceB) {$B$};
		\draw[->,forceblue,thick] (forceA)--(6.70,.98)
		node[right] {$+k\LL^{-1}\rr$};
		\draw[->,forceblue,thick] (forceB)--(8.30,1.79)
		node[left] {$-k\LL^{-1}\rr$};
		\draw[->,forceorange,thick] (forceA)--(6,-.95)
		node[right] {$-\mathbf f_a$};
		\draw[->,forceorange,thick] (forceB)--(9,3.70)
		node[right] {$+\mathbf f_a$};
	\end{tikzpicture}
	\caption{Spring--motor connector (left) and forces at its two attachment sites (right).
		Blue arrows indicate elastic forces and orange arrows the opposing motor forces; the physical forces are $\ell_0$ times the displayed quantities.
		The elastic-force directions are illustrated for $\LL=\Id$.
		Velocities $\mathbf u_A$ and $\mathbf u_B$ are measured relative to the surrounding network.
		The two endpoint drag balances determine the relative sliding velocity and its mobility.}
	\label{fig:endpoint-forces}
\end{figure}

Using $\ell_0$ as length unit, write $\rr=\rr_B-\rr_A$ for the attachment sites $A$ and $B$ (Fig.~\ref{fig:endpoint-forces}).
Their velocities relative to the network define the sliding drift
\begin{equation}\label{eq:relative-velocity}
	\us=\mathbf u_B-\mathbf u_A.
\end{equation}
Simple expressions for the elastic and active motor forces, per unit $\ell_0$, are
\begin{equation}\label{eq:physical-forces}
	\mathbf f_{\mathrm{el}}=-k\LL^{-1}\rr,\qquad
	\mathbf f_a=\kappa\QQ\rr.
\end{equation}
The corresponding physical forces are $\ell_0\mathbf f_{\mathrm{el}}$ and $\ell_0\mathbf f_a$; $k>0$ and $\kappa$ have units of force per length.
For polymeric strands, this anisotropic Hookean restoring force can represent Gaussian-chain entropic elasticity \citep{warner,oettinger}.
Here $k$ is an effective stiffness at the prescribed temperature, while $\LL$ describes the covariance of the relaxed chain statistics.
It fixes their natural dispersion rather than a nonzero rest vector for each connector.
The active force is the simplest linear force with nematic symmetry: it uses the same order tensor $\QQ$ as the active-stress ansatz, but acts on relative connector motion.
Its coefficient vanishes at zero chemical affinity and is proportional to $\dmu$ in linear response.

For identical endpoint friction tensors $\boldsymbol\Gamma_b$, the overdamped Newton equations (with negligible inertia) are
\begin{equation}\label{eq:endpoint-force-balance}
	\begin{aligned}
		0&=+k\LL^{-1}\rr-\mathbf f_a-\boldsymbol\Gamma_b\mathbf u_A,\\
		0&=-k\LL^{-1}\rr+\mathbf f_a-\boldsymbol\Gamma_b\mathbf u_B.
	\end{aligned}
\end{equation}
The forces have opposite signs at the two ends.
Subtracting the first equation from the second gives
\begin{equation}\label{eq:relative-force-balance}
	\boldsymbol\Gamma_b(\mathbf u_B-\mathbf u_A)
	=2\big(-k\LL^{-1}\rr+\mathbf f_a\big).
\end{equation}
Thus the friction of the relative coordinate is $\boldsymbol\Gamma_r=\boldsymbol\Gamma_b/2$.
With mobility $\mathbf M=\boldsymbol\Gamma_r^{-1}$, its drift is simply mobility times the sum of elastic and active forces:
\begin{equation}\label{eq:mobility-drift}
	\us=\mathbf M\big(-k\LL^{-1}\rr+\mathbf f_a\big).
\end{equation}
To account for anisotropic relative mobility, we choose
\begin{equation}\label{eq:relative-friction}
	\mathbf M=\frac{\B}{\gamma_s},\qquad \gamma_s>0.
\end{equation}
where $\gamma_s$ is a positive scalar friction coefficient setting the magnitude of the relative drag.
Conformation-dependent tensorial mobility is familiar in kinetic viscoelastic models \citep{giesekus,hutter}; proportionality to $\B$ is the constitutive choice made here.
Hence the deterministic relative drift is
\begin{equation}\label{eq:drift}
	\us=\frac{\B}{2\tau_s}\left(-\LL^{-1}\rr+\chi\QQ\rr\right),\qquad
	\tau_s=\frac{\gamma_s}{2k},\quad \chi=\frac{\kappa}{k}.
\end{equation}

Only $\tau_s$ and $\chi$ enter the normalised connector dynamics.
The parameter $\chi$ is dimensionless and measures the ratio of active to elastic force amplitudes; its relation to the stress coefficient $\zeta$ in \eqref{eq:standard-stress} is derived in Section~\ref{sec:comparison}.
Positive $\chi$ generates the contractile response considered below: a tensile held stress and free shortening along the positive eigenvector of $\QQ$.

\subsection{Second remodelling channel: connector sliding}\label{sec:diffusion}

The drift $\us$ in \eqref{eq:drift} describes mechanically driven relative sliding.
We supplement it with effective configurational diffusion to represent small unresolved rearrangements.
The It\^o SDE expresses the change of the dimensionless connector over a small time interval:
\begin{equation}\label{eq:general-sde}
	\dd\rr=\big((\nabla_x\vv)\rr+\us\big)\dd t
	+\sqrt{2\Dr}\,\dd\mathbf W_t.
\end{equation}
Here $\mathbf W_t$ is a three-dimensional standard Wiener process, with zero-mean increments and $\mathbb E[\dd W_i\dd W_j]=\delta_{ij}\dd t$.
The positive-definite tensor $\Dr$ is a configurational diffusivity, and its square root satisfies $\sqrt{2\Dr}\sqrt{2\Dr}^{\mathsf T}=2\Dr$.

The diffusion prevents the spring drift from collapsing the connector dispersion and allows the prescribed natural covariance $\B=\LL$ in the second moment calculation, as we shall see.
To calculate its required amplitude, temporarily retain only the elastic drift and diffusion, with flow, motors and renewal switched off.
Equation~\eqref{eq:general-sde} then has components
\begin{equation}\label{eq:passive-sde-components}
	\dd r_i=-\frac{(\B\LL^{-1})_{ik}r_k}{2\tau_s}\dd t
	+[\sqrt{2\Dr}]_{ik}\dd W_k.
\end{equation}
It\^o's product rule includes the quadratic variation of the two increments:
\begin{equation}\label{eq:ito-product}
	\dd(r_i r_j)=r_i\dd r_j+r_j\dd r_i+\dd r_i\dd r_j,
	\qquad \dd r_i\dd r_j=2D_{r,ij}\dd t.
\end{equation}
Substituting \eqref{eq:passive-sde-components} gives
\begin{equation}\label{eq:ito-product-expanded}
	\begin{aligned}
		\dd(r_i r_j)={}&\left[-\frac{(\B\LL^{-1})_{ik}r_k r_j
			+(\B\LL^{-1})_{jk}r_i r_k}{2\tau_s}+2D_{r,ij}\right]\dd t\\
		&+\left(r_i[\sqrt{2\Dr}]_{jk}+r_j[\sqrt{2\Dr}]_{ik}\right)\dd W_k.
	\end{aligned}
\end{equation}
The It\^o stochastic integral has zero expectation.
Using $\langle r_k r_j\rangle=B_{e,kj}$, the second moment therefore satisfies
\begin{equation}\label{eq:ito-covariance-general}
	\begin{aligned}
		\frac{\dd B_{e,ij}}{\dd t}
		&=-\frac{(\B\LL^{-1})_{ik}B_{e,kj}
			+(\B\LL^{-1})_{jk}B_{e,ik}}{2\tau_s}+2D_{r,ij},\\
		\dot\B&=-\frac{\B\LL^{-1}\B}{\tau_s}+2\Dr(\B).
	\end{aligned}
\end{equation}
The natural state $\B=\LL$ is an equilibrium, with $\dot\B=0$, only if $\Dr(\LL)=\LL/(2\tau_s)$.
One constitutive choice satisfying this condition is to take the diffusivity proportional to the current conformation, as for the mobility,
\begin{equation}\label{eq:diffusivity}
	\Dr(\B)=\frac{\B}{2\tau_s}.
\end{equation}
The final SDE for connector sliding is thus
\begin{equation}\label{eq:sde}
	\dd\rr=(\nabla_x\vv)\rr\,\dd t
	+\frac{\B}{2\tau_s}\left(-\LL^{-1}\rr+\chi\QQ\rr\right)\dd t
	+\frac{\B^{1/2}}{\sqrt{\tau_s}}\dd\mathbf W_t.
\end{equation}

The elastic and diffusive terms balance at $\B=\LL$.
Their coefficients depend on the population moment $\B(\xx,t)$ and are independent of the individual $\rr$.
Equilibrium fixes the diffusivity at $\LL$ but does not uniquely determine it elsewhere.
The particular choice \eqref{eq:diffusivity} has the advantage of reproducing the quadratic sliding law of the neo-Hookean continuum model without introducing another material parameter.

\subsection{The Fokker--Planck current}\label{sec:fp}

The SDE describes sliding; renewal remains the Poisson replacement process introduced above.
Follow a material centre $\dot\xx(t)=\vv(\xx(t),t)$ and define its conditional conformation density
$\widehat p(\rr,t)=p(\xx(t),\rr,t)$.
For a smooth compactly supported test function $\phi\colon\mathbb R^3\to\mathbb R$, It\^o's formula yields
\begin{equation}\label{eq:ito-test}
	\begin{aligned}
		\frac{\dd}{\dd t}\int_{\mathbb R^3}\phi(\rr)\widehat p(\rr,t)\,\dd\rr
		={}&\int_{\mathbb R^3}
		\big((\partial_{x_j}v_i)r_j+u_{s,i}\big)\partial_{r_i}\phi(\rr)\,
		\widehat p(\rr,t)\,\dd\rr\\
		&+\int_{\mathbb R^3}D_{r,ij}\partial_{r_i}\partial_{r_j}\phi(\rr)\,
		\widehat p(\rr,t)\,\dd\rr.
	\end{aligned}
\end{equation}
The coefficients are evaluated along $\xx(t)$; the stochastic integral has zero mean.
One integration by parts for the drift and two for the diffusion transfer the derivatives to the density \citep{oettinger}:
\begin{equation}\label{eq:fp-adjoint}
	\partial_t\widehat p(\rr,t)
	=-\partial_{r_i}\!\left[\big((\partial_{x_j}v_i)r_j+u_{s,i}\big)\widehat p(\rr,t)\right]
	+\partial_{r_i}\partial_{r_j}\!\left[D_{r,ij}\widehat p(\rr,t)\right].
\end{equation}
Because $\partial_{r_k}D_{r,ij}=0$, diffusion can be written as $\operatorname{div}_r(\Dr\nabla_r\widehat p)$.
Along the material path, $\partial_t\widehat p=\partial_t p+\vv\cdot\nabla_xp$.
Restoring renewal and using $\nabla_rp=(\nabla_r\log p)p$ gives the Fokker--Planck equation for sliding and renewal:
\begin{equation}\label{eq:fp-closed}
	\begin{aligned}
		\partial_t p+\vv\cdot\nabla_xp
		+\operatorname{div}_r\!\big[(\nabla_x\vv)\rr p\big]
		={}&\frac1{2\tau_s}\operatorname{div}_r
		\!\left[\B(\LL^{-1}\rr+\nabla_r\log p)p\right]\\
		&-\frac{\chi}{2\tau_s}\operatorname{div}_r(\B\QQ\rr p)+\nu(p_0-p).
	\end{aligned}
\end{equation}

This is a mean-field, or molecular-field, model.
The mobility, diffusion and configurational velocity experienced by one connector depend on population quantities such as $\B$ and the prescribed natural tensor $\LL$.
They do not require the instantaneous configuration of every neighbouring connector.

Comparison with \eqref{eq:p-kinematic} identifies the configurational transport velocity:
\begin{equation}\label{eq:current-velocity}
	\ww=\us-\Dr\nabla_r\log p
	=-\frac{\B}{2\tau_s}\left(\LL^{-1}\rr+\nabla_r\log p\right)
	+\frac{\chi}{2\tau_s}\B\QQ\rr.
\end{equation}
Its difference from the mechanical drift is the contribution of diffusion to probability transport.

\subsection{Comparison with the continuum law}
\label{sec:comparison}\label{sec:active-force}

We now evaluate the moment formula \eqref{eq:moment-currents} to obtain $\Js$ and identify $\Ta$ by comparison with the continuum law.
Normalisation and integration by parts give
\begin{equation}\label{eq:score-moment}
	\int_{\mathbb R^3} r_j\partial_{r_i}p(\xx,\rr,t)\,\dd\rr=-\delta_{ij},\qquad
	\langle(\nabla_r\log p)\otimes\rr\rangle=-\Id.
\end{equation}
Substituting \eqref{eq:current-velocity} into \eqref{eq:moment-currents}, the elastic, diffusive and active contributions are the three integrals
\begin{equation}\label{eq:three-moments}
	\begin{aligned}
		\Js={}&-\frac1{2\tau_s}\int_{\mathbb R^3}
		\big[\rr\otimes(\B\LL^{-1}\rr)+(\B\LL^{-1}\rr)\otimes\rr\big]p(\xx,\rr,t)\,\dd\rr\\
		&-\frac1{2\tau_s}\int_{\mathbb R^3}
		\big[\rr\otimes(\B\nabla_r p(\xx,\rr,t))+(\B\nabla_r p(\xx,\rr,t))\otimes\rr\big]\,\dd\rr\\
		&+\frac{\chi}{2\tau_s}\int_{\mathbb R^3}
		\big[\rr\otimes(\B\QQ\rr)+(\B\QQ\rr)\otimes\rr\big]p(\xx,\rr,t)\,\dd\rr\\
		={}&\frac1{\tau_s}\B(\Id-\LL^{-1}\B)+\frac{\chi}{\tau_s}\B\QQ\B.
	\end{aligned}
\end{equation}
The term $+\B/\tau_s$ comes from the diffusive current through \eqref{eq:score-moment}.
Together with the renewal moment, the closed rates are
\begin{equation}\label{eq:closed-moments}
	\Jt=\nu(\LL-\B),\qquad
	\Js=\frac1{\tau_s}\B(\Id-\LL^{-1}\B)+\frac{\chi}{\tau_s}\B\QQ\B.
\end{equation}
The moment closure is exact: the drift is linear in the individual connector and the diffusion depends only on its population moment.

In the neo-Hookean continuum model, \eqref{eq:continuum-sliding} reads
\begin{equation}\label{eq:sliding-match}
	\Js=\frac1{\tau_s}\B(\Id-\LL^{-1}\B)+\frac{2}{\rho\mu\tau_s}\Ta.
\end{equation}
Matching the active terms identifies
\begin{equation}\label{eq:active-identification}
	\Ta=\frac{\rho\mu\chi}{2}\B\QQ\B.
\end{equation}
The power assigned to this channel by \eqref{eq:chemical-power} is consequently
\begin{equation}\label{eq:active-power}
	P_a=\ip{\Ta}{\Js}
	=\frac{\rho\mu\chi}{2}\tr\!\left[\B^{-1}(\B\QQ\B)\B^{-1}\Js\right]
	=\frac{\rho\mu\chi}{2}\QQ\cdot\Js.
\end{equation}
The kinetic construction provides the sliding rate and fixes the active force within the chosen continuum law.
Equation~\eqref{eq:chemical-power} then assigns a chemical expenditure to that mechanical process: $r\dmu=P_a+r_0\dmu$.
If $r_0=0$, the resolved chemical rate is $r=P_a/\dmu$; nonzero $r_0$ accounts for expenditure whose mechanical effect is not resolved.
This is an energetic closure for the population model, rather than a count of reactions in an individual motor cycle.

The relation between $\chi$ and the active-stress coefficient $\zeta$ of \eqref{eq:standard-stress} becomes explicit in the fluid approximation.
We consider incompressible motion, weak activity and fast elastic relaxation, with $\teff|\nabla_x\vv|\ll1$ and flow and activity varying slowly compared with $\teff$.
Write
\[
\B=\LL+\mathbf B_1,
\]
where $\mathbf B_1$ is a small correction to the natural conformation.
To first order, the passive remodelling term is
$\B(\Id-\LL^{-1}\B)\simeq-\mathbf B_1$.
In the fluid approximation, $\teff\mathbf B_1\cv$ is of higher order, and the conformation balance gives
\[
\teff\LL\cv+\mathbf B_1
\simeq
\frac{2}{\rho\mu}\frac{\tau_t}{\tau_t+\tau_s}\Ta.
\]
Here $\nu=\tau_t^{-1}$ identifies the renewal rate with the linearised continuum turnover rate.

At this order, the active force \eqref{eq:active-identification} is evaluated at the natural conformation:
\[
\Ta\simeq\frac{\rho\mu\chi}{2}\LL\QQ\LL.
\]
The elastic correction is therefore determined explicitly:
\[
\mathbf B_1\simeq
-\teff\LL\cv
+\chi\frac{\tau_t}{\tau_t+\tau_s}\LL\QQ\LL.
\]
Using the neo-Hookean stress law
$\TT=\rho\mu(\LL^{-1}\B-\Id)$, with the incompressibility pressure understood, gives
\[
\TT\simeq
-\rho\mu\teff\LL^{-1}\LL\cv
+\rho\mu\chi\frac{\tau_t}{\tau_t+\tau_s}\QQ\LL.
\]

Finally, assume weak coupling between natural conformation and nematic order,
\[
\LL=\exp(b\QQ)\simeq\Id+b\QQ,\qquad |b\QQ|\ll 1,
\]
so that the active contribution to the stress tensor reads 
\begin{equation}\label{eq:effective-active-stress}
	\Tact \simeq \rho\mu\chi\frac{\tau_t}{\tau_t+\tau_s}\QQ.
\end{equation}
Comparison with $\Tact=-\zeta\dmu\QQ$ identifies
\begin{equation}\label{eq:activity-mapping}
	\zeta\dmu
	=-\rho\mu\chi\frac{\tau_t}{\tau_t+\tau_s}
	=-\rho\mu\frac{\teff}{\tau_s}\chi.
\end{equation}
Thus positive contractile $\chi$ corresponds to negative $\zeta$ for positive chemical affinity.
This stress-level relation holds in the fluid approximation with weak activity and weak coupling between natural conformation and nematic order.
Chemical expenditure remains determined by \eqref{eq:chemical-power}.

\section{A force-controlled activation test}\label{sec:numerics}

\begin{figure}[htbp]
	\centering
	\includegraphics[width=\textwidth]{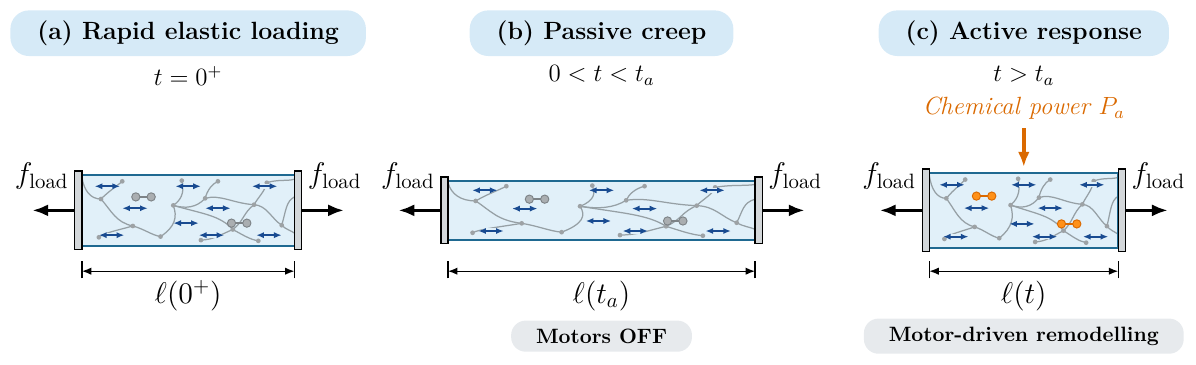}
	\caption{Schematic of the homogeneous uniaxial activation test under a constant tensile force $f_{\mathrm{load}}$, with the nematic director fixed along the loading axis.
		(a) Rapid application of the load produces an initial elastic extension.
		(b) For $0<t<t_a$, the motors are inactive and the transient network undergoes passive creep.
		(c) At $t=t_a$, motor activation supplies chemical power density $P_a$ to internal remodelling while the same tensile force is maintained.
		The lateral surfaces are traction-free, and the specimen volume remains constant.}
	\label{fig:activation-schematic}
\end{figure}

We consider one experiment on the continuum model: a tensile force is applied at $t=0$, the network creeps passively for a prescribed waiting time $t_a$, and the motors are then activated while the same force is maintained (Fig.~\ref{fig:activation-schematic}).
We calculate the specimen length and the motor chemical power expenditure.
Varying the activity and the sliding relaxation time within this protocol shows when activation slows the passive extension and when it produces actual shortening, together with the change in chemical power.

\subsection{Loading history and initial state}

Let $\ell_{\mathrm{ref}}$ and $A_0$ be the length and cross-sectional area of the initially unloaded specimen.
We assume homogeneous incompressible uniaxial deformation, with the director fixed along $x$:
\begin{equation}\label{eq:load-geometry}
	\begin{gathered}
		\FF=\operatorname{diag}(\lambda,\lambda^{-1/2},\lambda^{-1/2}),\qquad
		\ell=\lambda\ell_{\mathrm{ref}},\qquad A=A_0/\lambda,\\
		\LL=\Id,\qquad
		\QQ=\operatorname{diag}(Q_{11},Q_{22},Q_{22}),\qquad
		Q_{11}=\tfrac23,\quad Q_{22}=-\tfrac13.
	\end{gathered}
\end{equation}
In this example, we neglect the coupling between natural conformation and nematic order by setting $\LL=\Id$.
The fixed director still enters through the active motor forcing.
The tensile force $f_{\mathrm{load}}>0$ is constant, whereas the axial Cauchy stress, $N$, changes with the current area:
\begin{equation}\label{eq:force-test-cauchy-stress}
	N(t)=\frac{f_{\mathrm{load}}}{A(t)}
	=\lambda(t)\frac{f_{\mathrm{load}}}{A_0}.
\end{equation}

Write $\B=\operatorname{diag}(B_{11},B_{22},B_{22})$.
Neglecting inertia, the total Cauchy stress is
\begin{equation}\label{eq:force-test-stress}
	\begin{aligned}
		\TT&=-p\Id+\rho\mu(\LL^{-1}\B-\Id)\\
		&=\operatorname{diag}\!\big(
		-p+\rho\mu(B_{11}-1),\,
		-p+\rho\mu(B_{22}-1),\,
		-p+\rho\mu(B_{22}-1)\big).
	\end{aligned}
\end{equation}
The traction-free lateral surfaces require $\TT\mathbf e_y=\TT\mathbf e_z=\mathbf0$, hence $p=\rho\mu(B_{22}-1)$.

Substitution into the axial stress $N=\mathbf e_x\cdot\TT\mathbf e_x$ gives the force constraint
\begin{equation}\label{eq:constant-force}
	N=\rho\mu(B_{11}-B_{22})
	=\lambda\frac{f_{\mathrm{load}}}{A_0}.
\end{equation}

Before loading, $\lambda=1$, $\B=\Id$ and $\chi=0$.
We idealise the force application as fast compared with remodelling, so the reference metric is frozen during the initial elastic adjustment.
Consequently,
\begin{equation}\label{eq:force-step-initial}
	\begin{gathered}
		\rho\mu(\lambda_0-\lambda_0^{-2})=\frac{f_{\mathrm{load}}}{A_0},\qquad \lambda_0>1,\\
		\lambda(0^+)=\lambda_0,\qquad
		B_{11}(0^+)=\lambda_0^2,\qquad B_{22}(0^+)=\lambda_0^{-1}.
	\end{gathered}
\end{equation}
The first equation has a unique tensile root and fixes the instantaneous extension.
It expresses mechanical force balance, rather than a relaxed equilibrium: the loaded network subsequently creeps.

The dimensionless activity $\chi=\kappa/k$ follows the history
\begin{equation}\label{eq:delayed-activation}
	\chi(t)=
	\begin{cases}
		0,&0\leq t<t_a,\\
		\chi_0,&t\geq t_a,
	\end{cases}
	\qquad \chi_0>0.
\end{equation}
For a given sliding relaxation time, every activity level starts from the same passive history up to $t_a$.
The load stays on throughout the experiment.

\subsection{Reduced evolution equations and chemical power}

We solve the continuum remodelling law with the active force identified from the sliding model:
\begin{equation}\label{eq:force-test-continuum}
	\begin{gathered}
		\B\cv=\frac1\teff\B(\Id-\LL^{-1}\B)
		+\frac{2}{\rho\mu\tau_s}\Ta,\qquad
		\frac1\teff=\frac1{\tau_t}+\frac1{\tau_s},\\
		\Ta=\frac{\rho\mu\chi(t)}2\B\QQ\B.
	\end{gathered}
\end{equation}
Here $\tau_t$ and $\tau_s$ are the turnover and sliding relaxation times.
The turnover rate is $\Jt=\B(\Id-\LL^{-1}\B)/\tau_t$, as in the continuum model.

The velocity gradient is
\[
\nabla_x\vv=\frac{\dot\lambda}{\lambda}
\operatorname{diag}(1,-1/2,-1/2).
\]
With $\LL=\Id$, the two independent components of \eqref{eq:force-test-continuum} are therefore
\begin{equation}\label{eq:force-test-moments}
	\begin{aligned}
		\dot B_{11}
		&=2\frac{\dot\lambda}{\lambda}B_{11}
		+\frac{B_{11}(1-B_{11})}{\teff}
		+\frac{\chi(t)}{\tau_s}Q_{11}B_{11}^2,\\
		\dot B_{22}
		&=-\frac{\dot\lambda}{\lambda}B_{22}
		+\frac{B_{22}(1-B_{22})}{\teff}
		+\frac{\chi(t)}{\tau_s}Q_{22}B_{22}^2.
	\end{aligned}
\end{equation}
To determine the length rate, differentiate \eqref{eq:constant-force}, keeping $f_{\mathrm{load}}$ fixed:
\begin{equation}\label{eq:force-test-rate}
\dot B_{11}-\dot B_{22}
=(B_{11}-B_{22})\frac{\dot\lambda}{\lambda}.
\end{equation}

Substituting \eqref{eq:force-test-moments} into
\eqref{eq:force-test-rate} determines $\dot\lambda/\lambda$
as a function of the current conformation and activity.
We then integrate the two conformation equations and recover
the stretch from the force constraint \eqref{eq:constant-force}.

The sliding current and its contribution to chemical power are
\begin{align}
		J_{s,11}&=\frac{B_{11}(1-B_{11})+\chi(t)Q_{11}B_{11}^2}{\tau_s},\\
		J_{s,22}&=\frac{B_{22}(1-B_{22})+\chi(t)Q_{22}B_{22}^2}{\tau_s},\\
		P_a&=\ip{\Ta}{\Js}
		=\frac{\rho\mu\chi(t)}2\big(Q_{11}J_{s,11}+2Q_{22}J_{s,22}\big)
		=\frac{\rho\mu\chi(t)}3\big(J_{s,11}-J_{s,22}\big).
		\label{eq:force-test-power}
\end{align}
We set $r_0=0$, so that $P_a=r\dmu$ is the resolved chemical power per unit volume. The factor of two accounts for the two transverse directions; the last equality uses the values of $Q_{11}$ and $Q_{22}$ in \eqref{eq:load-geometry}. Both remodelling channels operate during passive creep, but $P_a=0$ before $t_a$ because $\chi=0$.

We simulate the force-controlled activation test for several values of $\tau_s$ and $\chi_0$, keeping $\tau_t$ fixed. At a given conformation, the active force $\Ta=(\rho\mu\chi_0/2)\B\QQ\B$ is then independent of $\tau_s$.
Since $\tau_s=\gamma_s/(2k)$ and $\chi_0=\kappa/k$, this comparison varies the sliding friction while retaining the ratio of motor-force and elastic-force amplitudes.
Changing $\tau_s$ also changes $\teff$, and therefore the passive creep rate.

We use the same force and observation times in every calculation:
\begin{equation}\label{eq:force-test-parameters}
	\frac{f_{\mathrm{load}}}{\rho\mu A_0}=0.06,\qquad
	\frac{t_a}{\tau_t}=3,\qquad
	\frac{T}{\tau_t}=8,\qquad
	\frac{\tau_s}{\tau_t}\in\{0.5,1,2\}.
\end{equation}
The activity amplitudes are $\chi_0=0.12$, $0.24$ and $0.48$.
Time is expressed in units of the fixed $\tau_t$, and power in units of $\rho\mu/\tau_t$.
These units are common to all panels and do not change with $\tau_s$.
All curves have the same initial elastic extension, $\lambda_0=1.020405$.
Their lengths at activation differ because the common waiting time allows more passive creep when relaxation is faster.

\begin{figure}[htbp]
	\centering
	\includegraphics[width=\textwidth]{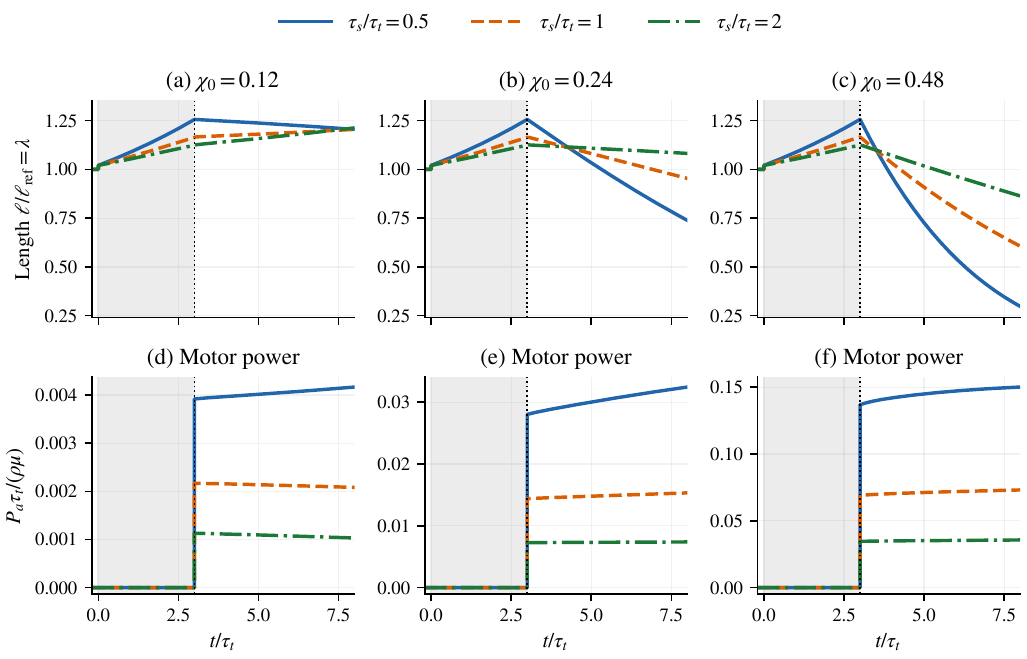}
	\caption{Force-controlled creep with delayed motor activation, with fixed turnover time $\tau_t$ and $f_{\mathrm{load}}/(\rho\mu A_0)=0.06$.
		The tensile force is applied at $t=0$; motors are activated at $t_a=3\tau_t$ and remain on until $T=8\tau_t$.
		The shaded interval is the passive waiting period, and the dotted line marks activation.
		Columns correspond to $\chi_0=0.12$, $0.24$ and $0.48$; colours and line styles distinguish $\tau_s/\tau_t=0.5$, $1$ and $2$.
		The top row shows the relative length $\ell/\ell_{\mathrm{ref}}=\lambda$, including the initial elastic jump.
		The bottom row shows motor power, normalised by the same scale $\rho\mu/\tau_t$ in every column; the vertical ranges differ between columns.
		The applied force, initial geometry, turnover time and waiting time are identical in every calculation.}
	\label{fig:load-activation}
\end{figure}

Figure~\ref{fig:load-activation} shows the length and motor power throughout the loading and activation history.
Each column corresponds to one activity amplitude; curves within a column differ only in $\tau_s$.
At $\chi_0=0.12$, the nonlinear calculation gives shortening for $\tau_s/\tau_t=0.5$, but continued extension for $\tau_s/\tau_t=1$ and $2$.
The larger activities produce actual shortening for all three sliding times over the observation interval. At each activity level, a shorter sliding relaxation time
gives a higher motor power in the simulations shown.
The motor power remains positive in all activated trajectories shown.
These calculations describe transient motion under load; they do not assume that the network reaches a new finite-length equilibrium.

%\FloatBarrier

\section{Conclusions}\label{sec:conclusions}

We have formulated a continuum description of active soft matter in which
chemical power drives internal remodelling rather than being specified
only through an additive stress.
The central constitutive distinction is between two remodelling rates,
$\Jt$ and $\Js$, only the latter being coupled to chemical power.
When the total deformation and conformation are stationary, these rates
can remain nonzero and opposite, with positive chemical power supplied
to the $\Js$ channel to sustain the elastic load despite the absence
of net remodelling.

A distinguishing feature is that chemical driving enters the dissipative
remodelling laws.
At a fixed internal state and chemical affinity, the associated
constitutive chemical rate is unchanged by velocity reversal, whereas
a time-reversed chemical trajectory would require the opposite rate.
Fuel consumption therefore does not become fuel production merely
by reversing the velocities.

The transient-network model supplies a possible microscopic interpretation
of the rate decomposition.
Connector renewal drives the second moment towards its natural value
and is associated with the chemically uncoupled rate $\Jt$.
Non-affine motion of the attachment sites generates a configurational
probability current and contributes to $\Js$.
This kinematic construction is independent of the particular microscopic
mechanisms responsible for that motion and of the sliding law used
to describe it.

An overdamped spring--motor balance, friction determined by the current
conformation, and effective anisotropic diffusion provide a constitutive
closure for the sliding current.
The It\^o-to-Fokker--Planck calculation identifies its current velocity
and yields an exactly closed second-moment equation.
Comparison with the continuum sliding law identifies
$\Ta=(\rho\mu\chi/2)\B\QQ\B$, and the continuum power pairing then
determines the transferred chemical power.
The sliding law agrees exactly with the chosen continuum specialisation,
whereas complete renewal produces a linear rather than quadratic turnover
rate.
Both turnover laws satisfy the same dissipation inequality and agree
to first order near the natural state.

The continuum example uses a single loading history: a force step,
a finite passive waiting time, and sustained motor activation under
the same force.
The finite-deformation calculations show how activity and relaxation
determine whether the specimen continues to extend or actually shortens,
together with the associated chemical power.
Material identification and comparison with experiments remain necessary.

For biological solids, a non-relaxing elastic contribution can be added
in parallel without changing the reduced remodelling dissipation.
For muscle applications, the two rates offer an effective representation
of internal reloading and relaxation.
At this level, the model does not resolve the detailed cross-bridge
chemistry or electrical activation of muscle tissue.
We expect the framework to provide a useful basis for more complete
theories incorporating these processes, together with ATP-dependent
attachment and detachment, molecular stepping, chemical losses and
limits imposed by motor backdriving.
Orientational dynamics and torque balance are also needed when the
nematic order is allowed to evolve.
In such extensions, the remodelling channels would continue to be
distinguished by their coupling to chemical power, retaining the
separation between observable deformation, internal remodelling
currents and chemical expenditure.

\subsection*{Declaration of generative AI use}
ChatGPT (OpenAI; model: GPT-6.1 Sol) assisted with manuscript drafting and revision, development of numerical code, checking of mathematical derivations and preparation of schematic illustrations. The author critically evaluated and revised these contributions, verified the mathematical arguments, computational results and cited literature, and assumes responsibility for the entire article.

\subsection*{Acknowledgements}
The author gratefully acknowledges the support from the Istituto Nazionale di Alta Matematica (INdAM) and the Gruppo Nazionale per la Fisica Matematica (GNFM).

%\bibliographystyle{cas-model2-names}

\bibliographystyle{elsarticle-harv}
\bibliography{references}

\end{document}